%% file: main.tex
\documentclass[9pt,twocolumn,twoside]{pnas-new}
\templatetype{pnasresearcharticle}

\usepackage{booktabs}
\input{numbers}      %
\input{numbers_law}  %
\newcommand{\Cl}{\mathcal{C}_2}
\newcommand{\pfail}{P_{\mathrm{fail}}}
\newcommand{\ket}[1]{|#1\rangle}
\newcommand{\SI}{\emph{SI Appendix}}

\title{A scaling law for logical gate error in color codes}

\author[a,1]{Ziqing Guo}
\author[a]{Ziwen Pan}
\author[b]{Jan Balewski}

\affil[a]{Texas Tech University, Lubbock, TX 79409}
\affil[b]{National Energy Research Scientific Computing Center, Lawrence Berkeley National Laboratory, Berkeley, CA 94720}

\leadauthor{Guo}

\significancestatement{Quantum computers need error correction, which repeatedly checks the encoded qubits for faults. Each check is itself a noisy operation, so how often to correct is a basic design choice. A simple two-term law for the error of an encoded gate as a function of the spacing between correction rounds was recently used to describe one experiment. We test this law in large simulations of color codes of six sizes and work out its consequences. The law gives the best spacing, explains why this spacing shortens as codes grow, and identifies the range of spacings in which a larger code gives a lower error. Its two parameters, the cost of a gate and the cost of a correction round, can be measured on current and future quantum hardware.}

\authorcontributions{Author contributions: J.B.\ conceived the research; Z.G., Z.P., and J.B.\ designed research; Z.G.\ performed research; Z.G.\ analyzed data; and Z.G., Z.P., and J.B.\ wrote the paper.}
\authordeclaration{The authors declare no competing interest.}
\correspondingauthor{\textsuperscript{1}To whom correspondence should be addressed. E-mail: ziqinguse@gmail.com}


\begin{abstract}
Quantum error correction safeguards computations through repeated correction rounds, although each round constitutes a noisy circuit. Determining the frequency of corrections is a fundamental design decision in fault-tolerant quantum computing. A recent experiment involving neutral atoms characterized the error of a logical gate at a specific code distance using a straightforward two-term law, which considers the correction interval as the number of logical gates between two rounds. This study examines the applicability of this law across various code distances and explores its implications. The law incorporates the fault content of a single logical gate and that of a single correction round, with an exponent determined by the code distance. Through randomized benchmarking of two logical qubits in simulated color codes across six distances, we demonstrate that the law accurately describes error over a broad range of intervals. The law provides the optimal interval in a closed form, which decreases as the code size increases, due to the heightened sensitivity of larger codes to faults accumulating between rounds. A correction round incurs a cost equivalent to multiple logical gates, attributed to check faults propagating to data qubits. When gate noise is altered independently, the optimal interval adjusts as predicted by the law, which is applicable to decoders utilizing the complete syndrome history. We envision that this law, whose two parameters can be measured on current hardware, will serve as a practical rule for scheduling error correction as fault-tolerant quantum computers scale to larger codes.
\end{abstract}

\dates{This manuscript was compiled on December 17, 2026}

\setboolean{displaywatermark}{false}
\makeatletter
\fancypagestyle{firststyle}{%
  \fancyhead{}%
  \fancyfoot[L]{}%
  \fancyfoot[R]{\footerfont\textbf{\thepage\textendash\pageref{LastPage}}}}
\makeatother

\begin{document}

\maketitle
\thispagestyle{firststyle}
\ifthenelse{\boolean{shortarticle}}{\ifthenelse{\boolean{singlecolumn}}{\abscontentformatted}{\abscontent}}{}

\dropcap{Q}uantum computers promise to solve problems that are out of reach for classical machines, but their physical qubits and gates are noisy. A useful computation needs many more operations than a physical qubit survives. Quantum error correction (QEC) closes this gap: It stores each logical qubit in many physical qubits and repeatedly measures checks that reveal the errors \cite{knill1998resilient,aharonov2008fault,gottesman1997stabilizer}. All leading hardware platforms, among them superconducting circuits \cite{google2025below}, trapped ions \cite{ryananderson2021realization}, and neutral atoms \cite{bluvstein2024logical}, follow this route.

Recent experiments have shown that QEC works in practice. Logical memories on superconducting processors lose information more slowly as the code grows \cite{google2023suppressing,google2025below,lacroix2025scaling}. Experiments have since moved from memory to computation, and they measure the error of a logical gate by logical randomized benchmarking (RB) \cite{combes2017logical,magesan2011scalable,vigneau2025detection,lacroix2025scaling}. On the Helios-1 trapped-ion processor, a logical two-qubit Clifford gate in a color code now has a lower error than its unencoded counterpart, and this error falls further as the code grows \cite{lavasani2026color}.

There is, however, one design choice that most of these experiments hold fixed: how often to correct. A correction round removes the faults that the logical gates have added, but its own circuits add new faults. If rounds are frequent, their faults dominate. If rounds are rare, gate faults accumulate between them. In the standard construction of fault tolerance, a correction step follows every gate \cite{knill1998resilient,aharonov2008fault}. Early studies of the Steane code showed that a longer spacing gives a lower error, and they gave the best number of gates between corrections for that code \cite{weinstein2014quantum,abunada2017optimizing}. For an idle surface-code memory, the best number of rounds in a given time grows with the code distance \cite{marton2025optimal}. Transversal gates make the question pressing, because a decoder that correlates the syndromes across gates needs only one round per gate, or fewer \cite{cain2024correlated,zhou2025algorithmic}. Simulations of surface codes with several transversal gates per round found the lowest space-time cost at more than one gate per round \cite{cain2024correlated}, and the Helios-1 experiment applied one round per seven logical gates \cite{lavasani2026color}. Most closely related to our work, a neutral-atom experiment varied the number of transversal CNOT gates per round at one code distance \cite{bluvstein2025architectural}. It found the lowest error at about three gates per round, and a heuristic law with two terms, one for the round and one for the gates, described its data. Such a law, if it holds for all distances, tells how often to correct and how this choice changes as codes grow.

Here we test this two-term law across code distances and work out its consequences. We call the number of logical gates between two rounds the correction interval $b$. The law has two parameters, the fault content of one logical gate and the fault content of one correction round, and an exponent that is fixed by the code distance. From the law we derive the best interval in closed form, the relation between the suppression factors of gates and of memory, and a threshold interval. We then test the law by logical RB of two qubits in simulated color codes of six distances. The law describes the simulated error over a wide range of intervals and explains why the best interval shortens as the code grows. We further rescale the noise of the logical gates alone, and we decode the same samples with and without the syndrome history. Finally, we use the law to relate the gate and memory suppression factors measured on Helios-1.

\section*{Logical Gates and Correction Rounds}
\begin{figure}[t]
\centering
\includegraphics[width=\columnwidth]{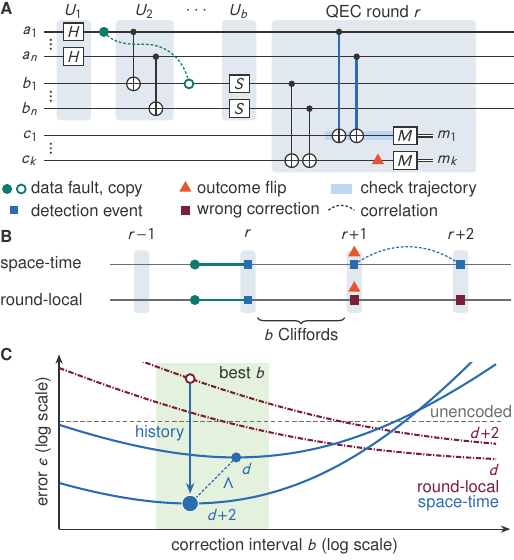}
\caption{Logical computation with correction rounds. (\textit{A}) One unit for two code blocks with data qubits $a_1,\dots,a_n$ and $b_1,\dots,b_n$. Transversal layers $U_1,\dots,U_b$ apply $b$ logical Cliffords, and a QEC round then measures all checks with ancillas $c_1,\dots,c_k$. The transversal CNOT copies a data fault on $a_1$ to $b_1$ (dashed arc). The blue band marks one check trajectory: The decoder maps its outcome back through $U_b\cdots U_1$ to form a detector. A fault on $c_k$ flips one outcome. (\textit{B}) The same faults in time, as the two decoders see them. The space-time decoder links the two detection events of a flipped outcome across rounds and leaves the data untouched, whereas the round-local decoder applies a correction at each of the two rounds. (\textit{C}) The law of Eq.~\ref{eq:model}. Round faults dominate at small $b$, and gate faults dominate at large $b$. With syndrome history (blue), the error has a minimum and decreases from distance $d$ to $d+2$ by the factor $\Lambda$; without history (maroon), the error increases with $d$. The arrow marks the gain from syndrome history at distance $d+2$, and the shaded region marks the best interval.}
\label{fig:schematic}
\end{figure}

A QEC code stores one logical qubit in $n$ physical data qubits. The code distance $d$ is the smallest number of physical errors that can change the logical state unnoticed, so a code of distance $d$ corrects up to $t=(d-1)/2$ faults. Errors are found by checks, i.e., parity measurements on a few data qubits through an ancilla qubit. A correction round measures every check once (Fig.~\ref{fig:schematic}\textit{A}), and a classical program, the decoder, infers the errors from the outcomes, which are called the syndrome.

The simplest logical gates are transversal: They apply the same physical gate to every data qubit of a code block, or to every pair of corresponding qubits of two blocks. One faulty physical gate then disturbs at most one data qubit per block. We use triangular 4.8.8 color codes \cite{bombin2006topological,landahl2011fault}, in which the Hadamard, $S$, and CNOT gates are all transversal \cite{kubica2015universal,gottesman1997stabilizer}. Every element of the two-qubit Clifford group $\Cl$ is then a product of transversal layers.

A logical computation is a repetition of one unit, $b$ logical Cliffords followed by one correction round (Fig.~\ref{fig:schematic}\textit{A}). Two decoders appear in this work. The space-time decoder, Chromobius \cite{gidney2023chromobius}, receives the syndromes of all rounds together. To compare outcomes across gates, it maps every check outcome back through the gates applied so far and compares it with the value one round earlier \cite{cain2024correlated}; this comparison is called a detector (\textit{Materials and Methods}). The round-local decoder is a control. It treats the syndrome of each round as exact and corrects at once (Fig.~\ref{fig:schematic}\textit{B}).

\section*{The Interval Law}
To show the principle of the law, let us consider one unit that is decoded with the complete syndrome history. Let $\lambda$ be the effective fault content that the gates of one logical Clifford add to a block, and let $\nu$ be the effective fault content of one round. We make two assumptions. First, the two contributions add, so the unit holds a fault content $x=b\lambda+\nu$ whatever its origin. Second, the unit fails when about $t+1$ faults combine into a logical error, as fault counting gives well below threshold. The unit then fails with probability $C_t x^{t+1}$, where $C_t$ counts the fault paths. Because the unit contains $b$ Cliffords, the error per logical Clifford is
\begin{equation}
\epsilon(b) \approx \frac{C_t\,(b\lambda+\nu)^{t+1}}{b}.
\label{eq:model}
\end{equation}
Eq.~\ref{eq:model} has the form that was used for the neutral-atom data at one distance, in which the detector error probability of a round and its increase per gate take the places of $\nu$ and $\lambda$ \cite{bluvstein2025architectural}. For $t=1$, it expands into three terms, proportional to $1/b$, 1, and $b$, as in the analysis of the Steane code \cite{abunada2017optimizing}.

This law can be viewed as a balance of two costs (Fig.~\ref{fig:schematic}\textit{C}). For a short interval, the round supplies most of the fault content, and its cost is shared among only a few gates, so the error falls as $1/b$. For a long interval, gate faults accumulate, and because a failure needs $t+1$ of them, the error rises as $b^{t}$. The best interval and the minimum error lie between the two regimes, at
\begin{equation}
b^{*}=\frac{\nu}{t\lambda},\qquad
\epsilon^{*}=C_t\,t\,\lambda\,\nu^{t}\left(1+\tfrac{1}{t}\right)^{t+1}.
\label{eq:optimum}
\end{equation}

Three consequences follow (\SI, section~1). First, the best interval shortens as the code grows, as $1/t$ when $\nu/\lambda$ is the same for all distances. A larger code fails at a higher order in the fault content, so it pays more for the faults that accumulate between rounds. The same trend holds for an idle memory, in which the best number of rounds per unit time grows with distance \cite{marton2025optimal}. Second, the minimum error is linear in $\lambda$ but of order $t$ in $\nu$. The suppression factor $\Lambda$, the ratio of the errors of two successive distances, is therefore set by the round: If $C_t\propto x_{\mathrm{th}}^{-(t+1)}$ for a threshold fault content $x_{\mathrm{th}}$, then $\Lambda$ approaches $x_{\mathrm{th}}/\nu$. Third, the curves of all distances cross at a threshold interval, at which the fault content of one unit reaches $x_{\mathrm{th}}$. Below the threshold interval, a larger code has a lower error.

\section*{Benchmarking of Logical Gates}
We obtain the error per logical Clifford from logical RB. Each sequence applies random elements of $\Cl$ and then the inverse of their product, so the ideal sequence returns the input state $\ket{00_L}$. A shot fails if the decoded output differs from $00$. Correction rounds divide the sequence into segments of $b$ Cliffords. The success probability decays exponentially with the sequence length, and the decay rate gives the error per Clifford $\epsilon$, which includes the share of the correction rounds (\textit{Materials and Methods}).

We simulated six color codes, from $d=5$ to $15$, with one depolarizing noise model, in which a two-qubit gate is four times as noisy as a one-qubit gate. For the three smaller codes, we scanned a dense grid of intervals, from a few Cliffords to more than one hundred; for the three larger codes, we scanned a shorter grid. An unencoded control applies the same sequences and the same gate noise to two physical qubits.

\begin{figure*}[t]
\centering
\includegraphics[width=\textwidth]{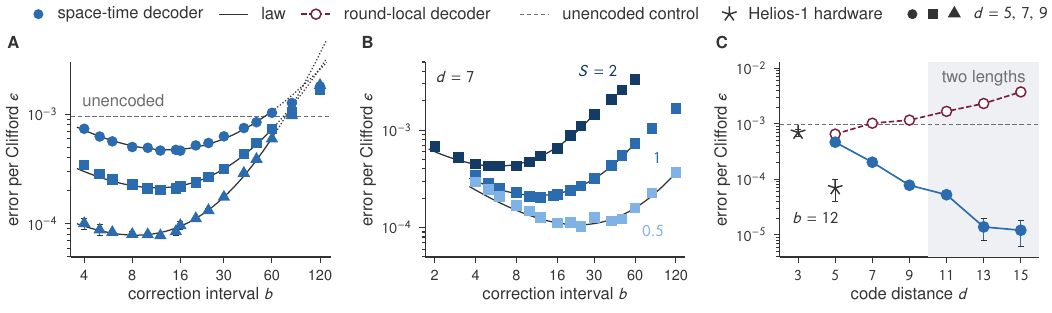}
\caption{The interval law and its tests, from logical RB of two qubits in 4.8.8 color codes. (\textit{A}) Error per Clifford against the correction interval for $d=5$, 7, and 9. Solid lines are fits of Eq.~\ref{eq:model} to the intervals $b\leq\bMaxFit$, and dotted lines extend them. (\textit{B}) Gate-noise-scale test at $d=7$, in which the noise of the logical gates is multiplied by $S=2$ (dark), 1, and 0.5 (light) at fixed round noise. Lines are the predictions of the $S=1$ fit, with no free parameter. (\textit{C}) Error per Clifford against the code distance at $b=12$ for two decoders that receive the same samples. Estimates for $d\geq11$ (shaded) use two sequence lengths. Stars show the Helios-1 hardware data for 6.6.6 color codes with $b=7$ and 68\% intervals \cite{lavasani2026color}. Error bars are 95\% intervals; most are smaller than the markers.}
\label{fig:results}
\end{figure*}

\section*{Error against the Correction Interval}
Figure~\ref{fig:results}\textit{A} shows the error per Clifford against the correction interval. Every curve has a minimum, and the law gives the reason. To the left of the minimum, the faults of the round set the error, and a longer interval shares them among more gates. To the right, the accumulated gate faults set the error, and the curve rises more steeply for a larger code, because the exponent of Eq.~\ref{eq:model} grows by one with every distance step.

We fitted Eq.~\ref{eq:model} with two free parameters at each distance, the ratio $\nu/\lambda$ and the prefactor. The fits follow the data over the fitted range (Fig.~\ref{fig:results}\textit{A} and \SI, Table~S1). This agreement supports the two assumptions of the law: Gate faults and round faults act as one pool, and a unit fails at order $t+1$ in this pool.

The fitted ratio $\nu/\lambda$ shows that one round costs as much as many logical Cliffords, far more than the ratio of their gate counts suggests (\SI, section~2). We attribute the difference to the way in which faults spread. A fault in a transversal layer disturbs at most one data qubit per block. A fault in a check circuit can flip the outcome of the check, and because our circuits measure each weight-8 check with a single unflagged ancilla, it can also spread to as many as four data qubits \cite{chao2018quantum}. A round fault thus brings the unit much closer to a logical error than a gate fault does.

The ratio $\nu/\lambda$ changes little with distance, so the best interval shortens as the code grows (\SI, Table~S1), as Eq.~\ref{eq:optimum} states. The cause is again the order at which a code fails. An interval that is too short adds only the shared cost of the extra rounds, whereas an interval that is too long is penalized with a power that grows with the distance (\SI, section~3). An interval that is tuned on a small code is therefore too long for a large one.

At the longest intervals, the curves of different distances converge and cross (Fig.~\ref{fig:results}\textit{A}). There, the fault content of a single unit approaches the threshold fault content, so the higher order of a larger code brings no further gain. The data also lie below the dotted extensions of the fits, as expected when the failure probability of a unit is large enough to saturate. The crossing defines the threshold interval of the pipeline, and the law applies below it.

\section*{Suppression with Code Distance}
Below the threshold interval, the error decreases geometrically with distance (Fig.~\ref{fig:results}\textit{C}), and near the best interval the encoded gate is better than the unencoded control at every distance. Each distance step adds one more fault that a logical error requires, so it multiplies the error by about $\nu/x_{\mathrm{th}}$. At the best interval, the law gives $\Lambda=g(t)\,x_{\mathrm{th}}/\nu$, where the factor $g(t)<1$ accounts for the shorter best interval of the larger code and approaches 1 for large $t$ (\SI, section~1). The suppression factor should therefore increase slowly with distance. The data show this increase, and division by $g(t)$ gives nearly the same $x_{\mathrm{th}}/\nu$ from the two distance steps of the smaller codes (\SI, section~4). Together with $\nu/\lambda$, this value gives an estimate of the threshold interval without a further fit, which the measured crossings approach from above as the distance grows.

\section*{Rescaling of the Gate Noise}
The law assigns its two parameters to two parts of the noise. To test this assignment, we doubled and halved the error probabilities of all gates in the logical Clifford layers ($S=2$ and $S=0.5$), left the correction rounds unchanged, and repeated the interval scan (Fig.~\ref{fig:results}\textit{B}). With the parameters of the $S=1$ fit and no new parameter, the law predicts the new curves: When the gate noise doubles, the best interval halves and the minimum error doubles, and conversely (\SI, Table~S2).

The reason is that the gate noise enters only through $\lambda$. A unit with gate-noise scale $S$ and interval $b$ holds the same fault content as an unscaled unit with interval $Sb$. The curve therefore moves along the interval axis by the factor $1/S$, and the error per gate at the minimum scales with $S$. The same data test the first assumption without reference to the power law. If gate faults and round faults add, the failure probability of a unit, $b\epsilon$, depends on $b$ and $S$ only through the product $Sb$, and the three noise scales indeed give nearly the same $b\epsilon$ at equal $Sb$ (\SI, section~5). The two parameters of the law thus correspond to two separate parts of the noise.

\section*{Role of the Syndrome History}
Figure~\ref{fig:results}\textit{C} compares the two decoders on the same circuit samples. With the space-time decoder, the error falls with distance; with the round-local decoder, it rises. One type of fault causes the difference. In a 2D color code, one fault in a check circuit can flip a check outcome while the data remain intact \cite{dennis2002topological,bombin2015single}. The space-time decoder sees two detection events for this fault, one at each of two successive rounds, pairs them, and leaves the data untouched (Fig.~\ref{fig:schematic}\textit{B}). The round-local decoder takes the flipped outcome for a data error and corrects it. A flipped check in the bulk has no weight-one explanation, so this correction extends to the boundary of the code, and its weight grows with $d$. A larger code also has more checks that can flip.

A longer interval lowers the round-local error, because fewer rounds give fewer flipped outcomes, but the gain from distance stays with the space-time decoder (\SI, Table~S3). The syndrome history is thus what turns a larger code into a lower error, and the law applies to decoders that use it.

\section*{Comparison with a Trapped-Ion Experiment}
At equal distance, the logical error of the Helios-1 experiment \cite{lavasani2026color} is lower than ours (Fig.~\ref{fig:results}\textit{C}), although the unencoded errors of the two nearly coincide. In the terms of the law, the difference lies in $\nu$. The Helios-1 pipeline uses a Bell-flag check round for state preparation, SWAP-superdense check circuits with leakage reduction, and a most-likely-error decoder \cite{beni2025tesseract}, all of which lower the fault content of a round, whereas our rounds use single unflagged ancillas.

The law also relates two quantities of the hardware data. A memory experiment is the limit of the unit without gates, so its suppression factor is $x_{\mathrm{th}}/\nu$, and the gate suppression factor at the best interval is $g(t)$ times this value. Because $g(t)<1$, distance should suppress gate errors less than memory errors, and the difference should be largest at the first step, from $d=3$ to 5. The experiment indeed reports a smaller suppression factor for gates than for memory at this step \cite{lavasani2026color}. If the device operates near its best interval, the predicted and the measured gate values agree within the experimental uncertainty (\SI, section~8). An interval scan on hardware at one distance would test the law directly.

\section*{Discussion}
In summary, we have tested a two-term scaling law for the error per logical gate as a function of the correction interval, by logical RB in simulated color codes of six distances, and we have derived its consequences. Two numbers place a QEC pipeline on the curve: the ratio $\nu/\lambda$, which follows from an interval scan at one distance, and $x_{\mathrm{th}}/\nu$, which follows from one distance step. From these two numbers follow the best interval at every distance, the suppression factor between distances, and the threshold interval.

The law also shows where to invest. One can lower the error of a logical gate by improving the gate or by improving the correction round, and the two are not equivalent. The minimum error is linear in $\lambda$ but of order $t$ in $\nu$, and the suppression factor approaches $x_{\mathrm{th}}/\nu$. In our pipeline a round fault is far more damaging than a gate fault, so the round is the place to invest: Flags and other controls of hook faults \cite{chao2018quantum,chamberland2020triangular} should raise $\Lambda$ and lengthen the best interval at once. Two further design rules follow. The interval should shorten as the code grows, in proportion to $1/t$, and the decoder should use the syndrome history.

Our work builds on three approaches to the evaluation of logical operations: benchmarking of encoded gates and circuits on hardware \cite{ryananderson2021realization,bluvstein2024logical,paetznick2026improved,dasu2026computing}, comparison of simulated with measured logical errors \cite{manor2026simtoreal,takou2026logical,xiao2026insitu}, and simulation of deep logical circuits under correlated decoding \cite{cain2024correlated,zhou2025algorithmic}. The first two give the error of one device at one operating point. The third established that a constant number of rounds per transversal gate suffices, and that several gates per round can lower the space-time cost of surface codes, with a separate fit for each schedule \cite{cain2024correlated}. The two-term form itself was introduced for a neutral-atom experiment at one distance \cite{bluvstein2025architectural}. Our contribution is the test of this form across distances and intervals, the separate control of its two parameters, and its closed-form consequences: the best interval and its change with distance, the relation between gate and memory suppression, and the threshold interval.

Our simulations use a depolarizing noise model for gates, with ideal preparation and measurement, one code family, and one check circuit. These choices set the values of $\lambda$ and $\nu$. Idle and measurement errors would add to $\nu$, and flagged check circuits or a circuit-level decoder would lower it; in each case we expect the form of the law to remain. The derivation uses no property of color codes. It needs transversal logical gates, so that a gate adds faults without a correction round and keeps them apart within a block, and a decoder that uses the syndrome history. For a code and a circuit in which a unit fails at order $q$ in the fault content, Eq.~\ref{eq:model} becomes $\epsilon(b)\approx C\,(b\lambda+\nu)^{q}/b$, with $b^*=\nu/[(q-1)\lambda]$. Every CSS code has a transversal CNOT between two blocks \cite{gottesman1997stabilizer}, and self-dual CSS codes, which include bivariate bicycle codes of high rate, also have a transversal Hadamard gate \cite{bravyi2024high,liang2025selfdual}. The law can thus be tested on other code families, such as surface codes \cite{fowler2012surface} and bivariate bicycle codes. Lattice surgery, in which a logical gate is itself a sequence of rounds, calls for a separate treatment.

Finally, we note a parallel with classical computing. How often to save the state of a long calculation is an old question of high-performance computing \cite{young1974first}. Frequent checkpoints spend time on saving, rare checkpoints lose the work that a failure destroys, and the Young--Daly rule balances the two costs \cite{young1974first,daly2006higher}. A correction round plays the role of the checkpoint, with one difference: A code tolerates several faults per interval, so the balance depends on the code distance. We expect that the interval law can serve the same purpose for fault-tolerant quantum computers, on current as well as future generations of hardware.

\matmethods{
\subsection*{Color Codes, Circuits, and Noise}
We generated triangular 4.8.8 color codes with $d=5$ to 15, which have $n=(d^2+2d-1)/2=17$, 31, 49, 71, 97, and 127 data qubits. Each of the $(n-1)/2$ faces of a code has weight 4 or 8 and supports one $X$-type check and one $Z$-type check. The code is a self-dual CSS code with face weights that are multiples of four, so the transversal Hadamard and $S$ gates apply the logical Hadamard gate and the logical $S$ or $S^\dagger$ \cite{kubica2015universal}, and a transversal CNOT between two blocks applies the logical CNOT \cite{gottesman1997stabilizer}. A unitary encoder of Hadamard gates and a CNOT network prepares $\ket{0_L}$ in each block \cite{cleve1997efficient}. Each QEC round measures every face check of both blocks: i) a $Z$-type check uses CNOTs from its data qubits to one fresh ancilla; ii) an $X$-type check applies Hadamard gates to its ancilla before and after CNOTs from the ancilla to the data qubits. The CNOTs of one check act in a fixed order on a single ancilla. After the last Clifford, we measure all data qubits in the $Z$ basis; these outcomes give the final $Z$-type detectors and the two logical observables.

A depolarizing channel with the convention of Qiskit \cite{javadiabhari2024qiskit} follows every gate, including every Pauli gate and every encoder gate. A one-qubit gate has $p_1=10^{-4}$, and a two-qubit gate has $p_2=4\times10^{-4}$. In Stim \cite{gidney2021stim}, these channels are \texttt{DEPOLARIZE1}($3p_1/4$) and \texttt{DEPOLARIZE2}($15p_2/16$), which give the same probability for each nonidentity Pauli. Preparation, reset, measurement, and idling are ideal.

\subsection*{Logical Randomized Benchmarking}
Each sequence contains $M$ logical Cliffords: $M-1$ uniform random elements of $\Cl$, followed by the inverse of their product. Both logical qubits are measured in the $Z$ basis at the end, and the failure probability $\pfail(M)$ is the mean failure fraction over random sequences. Averaging over $\Cl$ converts each noise channel into a depolarizing channel \cite{dankert2009exact}, so that $1-\pfail(M)=Af^{M}+1/4$ if every logical Clifford carries the same effective noise \cite{magesan2011scalable,magesan2012characterizing}. The amplitude $A$ absorbs preparation and readout errors, and the error per Clifford, $\epsilon=\tfrac{3}{4}(1-f)$, is the average infidelity of the effective noise \cite{nielsen2002simple}. We therefore fit
\begin{equation}
\ln\!\left[\tfrac{3}{4}-\pfail(M)\right] = M\ln\!\left(1-\tfrac{4}{3}\epsilon\right) + \ln A .
\label{eq:decay}
\end{equation}
The decoder acts at the rounds, so we hold the correction interval $b$ fixed and set $M=(R+1)b$: $R$ rounds divide the sequence into $R+1$ equal segments, and the final measurement of the data qubits supplies the last syndrome. The Helios-1 experiment uses the same schedule with $b=7$ \cite{lavasani2026color}. Eq.~\ref{eq:decay} then returns an error per Clifford that includes $1/b$ of the cost of a round. RB of such a unit is valid when its effective noise varies only weakly over $\Cl$ \cite{proctor2017what,wallman2018randomized}. The decay is exponential near the best interval, where four sequence lengths are available \cite{ceasura2022nonexponential} (\SI, section~6).

\subsection*{From RB Sequences to Detectors}
For each length $M\in\{120,240,360,480\}$, we sampled 100 sequences of $M-1$ uniform two-qubit Cliffords with Qiskit and appended the inverse. Each Clifford is a word of Hadamard, $S$, $S^\dagger$, CNOT, and Pauli gates; on average, a word has $\nCXperCl$ CNOTs, $\nHSperCl$ Hadamard, $S$, or $S^\dagger$ gates, and $\nPauliperCl$ Pauli gates. All distances, both decoders, and all noise scales use the same 100 sequences at each $M$, and different lengths use independent sequences.

A transversal Clifford maps each stabilizer to a stabilizer, and a transversal CNOT can map a check of one block to a product of checks from both blocks. Formally, let $V_r$ be the product of all Cliffords before round $r$. For each stabilizer generator $g$ of the initial frame, $V_r g V_r^\dagger$ is a product of checks that round $r$ measures. The XOR of these outcomes gives the value of $g$ at round $r$, and its XOR with the value at round $r-1$ is a detector, which is zero without faults and flips for a nearby fault.

\subsection*{Decoders}
The space-time decoder is Chromobius \cite{gidney2023chromobius}. It receives the detectors of all rounds and of the final readout and returns one correction at the end. Its detector error model uses the detector coordinates and colors of the circuit and a phenomenological prior, in which each data error and each outcome error has probability 0.01. The round-local decoder applies the minimum-weight correction for the syndrome of each round and propagates it as a Pauli frame. It uses an exact minimum-weight table for $d\leq9$. For $d\geq11$, it solves each observed syndrome on demand: The search is exact through weight 7, certified at weight 8, and greedy above weight 8. Both decoders receive the same samples.

\subsection*{Fitting of the Decay and of the Law}
For each point, $\pfail$ is the mean of the 100 sequence failure fractions, and its standard error comes from the spread across sequences. We fit Eq.~\ref{eq:decay} by weighted least squares in $\ln(\tfrac{3}{4}-\pfail)$; the 95\% intervals for $\epsilon$ come from $2\times10^4$ parametric bootstrap samples. An interval with two lengths determines $\epsilon$ and $A$ directly. We fit Eq.~\ref{eq:model} to $\epsilon(b)$ by weighted least squares over the intervals below the region in which the curves of different distances meet, and we multiply the parameter errors by $\sqrt{\chi^2/\mathrm{dof}}$ when this factor exceeds 1. The measured $b^*$ is the minimum of a weighted quadratic in $\ln b$ through the points within a factor of 2.5 of the lowest one. A crossing is a linear interpolation, or for $d=5$ and 7 an extrapolation, of $\ln\epsilon$ in $\ln b$ between the last two intervals. For $\Lambda$, we divide the bootstrap samples of two distances; the shared sequences correlate the two distances positively, so these intervals are conservative. The fitted offset $\tfrac{3}{4}-A$ separates fixed costs, such as the encoder, from the error per Clifford (\SI, section~6).

\subsection*{Specific Methods for Fig.~2}
Each curve in Fig.~\ref{fig:results}\textit{A} uses 13 to 17 values of $R$ per length; we kept each interval that exists at two or more lengths, and the intervals $b=6$, 12, 24, and 60 exist at all four. Distances $d\geq11$ use two lengths, $M=120$ and 240. We sampled 1,000 shots per sequence, so each point has $10^5$ shots. The unencoded control (dashed line) uses 4,000 shots per sequence. In Fig.~\ref{fig:results}\textit{B}, $p_1$ and $p_2$ are multiplied by $S$ for the gates of the logical Clifford layers only, and the runs use \nLengthsDouble{} lengths; we show $d=7$, and the results for $d=5$ and 9 are in \SI, Table~S2. Fig.~\ref{fig:results}\textit{C} shows the interval $b=12$, which is within one Clifford of the measured best interval for $d=5$ and 7; the hardware points \cite{lavasani2026color} were measured on 6.6.6 color codes at $b=7$ with the pipeline of ref.~\citenum{lavasani2026color} and are shown for reference.
}

\showmatmethods{}

\section*{Data, Materials, and Software Availability}
The simulation code, the RB sequence pools, the sweep data, the analysis scripts, and the figure sources have been deposited in Zenodo (\url{https://doi.org/10.5281/zenodo.25342437}) \cite{guo2026intervaldata}.

\acknow{This research used resources of the National Energy Research Scientific Computing Center, a DOE Office of Science User Facility supported by the Office of Science of the U.S.\ Department of Energy under Contract No.\ DE-AC02-05CH11231 using NERSC award NERSC DDR-ERCAP0035700.}

\showacknow{}

\input{main.bbl}
\input{si_appendix}

\end{document}

%% file: numbers.tex
\newcommand{\AmaxST}{0.753}
\newcommand{\AminST}{0.746}
\newcommand{\LambdaFiveSeven}{2.30}
\newcommand{\LambdaFiveSevenHi}{2.38}
\newcommand{\LambdaFiveSevenLo}{2.22}
\newcommand{\LambdaInfFiveSeven}{3.2}
\newcommand{\LambdaInfSevenNine}{3.3}
\newcommand{\LambdaModelRisePercent}{9}
\newcommand{\LambdaRisePercent}{13}
\newcommand{\LambdaSevenNine}{2.60}
\newcommand{\LambdaSevenNineHi}{2.75}
\newcommand{\LambdaSevenNineLo}{2.46}

\newcommand{\chiSTFive}{0.1}
\newcommand{\chiSTNine}{2.0}
\newcommand{\chiSTSeven}{0.2}

\newcommand{\dataRatioNineFive}{2.6}
\newcommand{\epsFirstOrder}{9.6\times10^{-4}}

\newcommand{\epsRLFifteenBTwelve}{3.8\times10^{-3}}
\newcommand{\epsRLFiveBSix}{1.1\times10^{-3}}
\newcommand{\epsRLFiveBSixty}{7.1\times10^{-4}}
\newcommand{\epsRLFiveBTwelve}{6.5\times10^{-4}}
\newcommand{\epsRLFiveBTwentyFour}{4.8\times10^{-4}}
\newcommand{\epsRLNineBSix}{2.0\times10^{-3}}
\newcommand{\epsRLNineBSixty}{6.4\times10^{-4}}
\newcommand{\epsRLNineBTwelve}{1.2\times10^{-3}}
\newcommand{\epsRLNineBTwentyFour}{7.8\times10^{-4}}
\newcommand{\epsRLSevenBSix}{1.8\times10^{-3}}
\newcommand{\epsRLSevenBSixty}{6.3\times10^{-4}}
\newcommand{\epsRLSevenBTwelve}{1.0\times10^{-3}}
\newcommand{\epsRLSevenBTwentyFour}{6.5\times10^{-4}}

\newcommand{\epsRatioNineFifteen}{6.5}

\newcommand{\epsSTFifteenBTwelve}{1.2\times10^{-5}}
\newcommand{\epsSTFiveBSix}{5.7\times10^{-4}}
\newcommand{\epsSTFiveBSixty}{1.0\times10^{-3}}
\newcommand{\epsSTFiveBTwelve}{4.7\times10^{-4}}
\newcommand{\epsSTFiveBTwentyFour}{5.5\times10^{-4}}
\newcommand{\epsSTNineBSix}{8.4\times10^{-5}}
\newcommand{\epsSTNineBSixty}{6.0\times10^{-4}}
\newcommand{\epsSTNineBTwelve}{7.8\times10^{-5}}
\newcommand{\epsSTNineBTwentyFour}{1.3\times10^{-4}}
\newcommand{\epsSTSevenBSix}{2.5\times10^{-4}}
\newcommand{\epsSTSevenBSixty}{7.3\times10^{-4}}
\newcommand{\epsSTSevenBTwelve}{2.0\times10^{-4}}
\newcommand{\epsSTSevenBTwentyFour}{2.7\times10^{-4}}

\newcommand{\epsUnenc}{9.6\times10^{-4}}
\newcommand{\epsUnencHi}{9.7\times10^{-4}}
\newcommand{\epsUnencLo}{9.5\times10^{-4}}
\newcommand{\gModelThree}{0.78}
\newcommand{\gModelTwo}{0.71}
\newcommand{\gainFive}{2.1}
\newcommand{\gainNine}{12.3}
\newcommand{\gainSeven}{4.7}
\newcommand{\hwGapFive}{6.7}
\newcommand{\nCXperCl}{1.50}
\newcommand{\nHSperCl}{6.97}
\newcommand{\nOneperCl}{8.48}
\newcommand{\nPauliperCl}{1.51}
\newcommand{\nuOverThPercent}{30}
\newcommand{\offsetRatioNineFifteen}{1.4}
\newcommand{\offsetSTFifteen}{0.0031}
\newcommand{\offsetSTNine}{0.0045}

\newcommand{\rSTFiveBSixty}{2.21}

\newcommand{\rSTNineBSix}{1.07}
\newcommand{\rSTNineBSixty}{7.63}

\newcommand{\rSTSevenBSix}{1.24}
\newcommand{\rSTSevenBSixty}{3.60}

\newcommand{\roundRLFive}{0.0066}
\newcommand{\roundRLNine}{0.0118}
\newcommand{\roundRLSeven}{0.0111}
\newcommand{\unencDiffPercent}{1}

%% file: numbers_law.tex
\newcommand{\LambdaStarElevenThirteen}{2.51}
\newcommand{\LambdaStarFiveSeven}{2.29}
\newcommand{\LambdaStarMean}{2.4}
\newcommand{\LambdaStarNineEleven}{1.85}
\newcommand{\LambdaStarSevenNine}{2.67}
\newcommand{\LambdaStarThirteenFifteen}{2.70}
\newcommand{\bGridMax}{120}

\newcommand{\bMaxFit}{60}
\newcommand{\bStarDecEleven}{7.5}
\newcommand{\bStarDecFifteen}{5.8}
\newcommand{\bStarDecFive}{12.4}
\newcommand{\bStarDecNine}{8.9}
\newcommand{\bStarDecSeven}{11.6}
\newcommand{\bStarDecThirteen}{8.1}

\newcommand{\bStarFive}{12}
\newcommand{\bStarHiDecEleven}{8.2}
\newcommand{\bStarHiDecFifteen}{7.0}
\newcommand{\bStarHiDecFive}{12.9}
\newcommand{\bStarHiDecNine}{9.4}
\newcommand{\bStarHiDecSeven}{11.9}
\newcommand{\bStarHiDecThirteen}{9.4}

\newcommand{\bStarLawEleven}{7.7}
\newcommand{\bStarLawFifteen}{5.7}
\newcommand{\bStarLawFive}{13.4}
\newcommand{\bStarLawNine}{8.4}
\newcommand{\bStarLawSeven}{11.5}
\newcommand{\bStarLawThirteen}{6.4}
\newcommand{\bStarLoDecEleven}{6.5}
\newcommand{\bStarLoDecFifteen}{4.6}
\newcommand{\bStarLoDecFive}{11.9}
\newcommand{\bStarLoDecNine}{8.4}
\newcommand{\bStarLoDecSeven}{11.3}
\newcommand{\bStarLoDecThirteen}{5.8}

\newcommand{\bStarNine}{9}
\newcommand{\bStarScaledDoubleFive}{6}
\newcommand{\bStarScaledDoubleNine}{4}
\newcommand{\bStarScaledDoubleSeven}{6}
\newcommand{\bStarScaledHalfFive}{25}
\newcommand{\bStarScaledHalfNine}{18}
\newcommand{\bStarScaledHalfSeven}{24}
\newcommand{\bStarSeven}{12}

\newcommand{\chiLawEleven}{1.5}
\newcommand{\chiLawFifteen}{0.7}
\newcommand{\chiLawFive}{6.2}

\newcommand{\chiLawNine}{2.6}
\newcommand{\chiLawSeven}{4.6}
\newcommand{\chiLawThirteen}{2.7}
\newcommand{\collapseMaxDouble}{10}
\newcommand{\collapseMaxHalf}{21}
\newcommand{\collapseMeanDouble}{2}
\newcommand{\collapseMeanHalf}{3}
\newcommand{\crossFiveSeven}{151}
\newcommand{\crossLaw}{76}
\newcommand{\crossSevenNine}{95}
\newcommand{\damageFive}{10}

\newcommand{\damageNine}{11}
\newcommand{\damageSeven}{11}
\newcommand{\devLawEleven}{21}
\newcommand{\devLawFifteen}{84}
\newcommand{\devLawFive}{5}
\newcommand{\devLawFullRange}{32}

\newcommand{\devLawNine}{8}
\newcommand{\devLawSeven}{13}
\newcommand{\devLawThirteen}{54}
\newcommand{\epsStarEleven}{4.2\times10^{-5}}
\newcommand{\epsStarFifteen}{6.2\times10^{-6}}
\newcommand{\epsStarFive}{4.7\times10^{-4}}
\newcommand{\epsStarNine}{7.7\times10^{-5}}
\newcommand{\epsStarRatioDoubleFive}{1.98}
\newcommand{\epsStarRatioDoubleNine}{2.00}
\newcommand{\epsStarRatioDoubleSeven}{2.02}
\newcommand{\epsStarRatioHalfFive}{0.50}
\newcommand{\epsStarRatioHalfNine}{0.48}
\newcommand{\epsStarRatioHalfSeven}{0.51}
\newcommand{\epsStarScaledDoubleFive}{9.4\times10^{-4}}
\newcommand{\epsStarScaledDoubleNine}{1.6\times10^{-4}}
\newcommand{\epsStarScaledDoubleSeven}{4.2\times10^{-4}}
\newcommand{\epsStarScaledHalfFive}{2.4\times10^{-4}}
\newcommand{\epsStarScaledHalfNine}{3.7\times10^{-5}}
\newcommand{\epsStarScaledHalfSeven}{1.1\times10^{-4}}
\newcommand{\epsStarSeven}{2.1\times10^{-4}}
\newcommand{\epsStarThirteen}{1.7\times10^{-5}}
\newcommand{\epsTopFive}{1.8\times10^{-3}}
\newcommand{\epsTopNine}{1.8\times10^{-3}}
\newcommand{\epsTopSeven}{1.7\times10^{-3}}
\newcommand{\gModelOne}{0.59}
\newcommand{\hwLambdaGatePredicted}{7}
\newcommand{\nCliffCXFive}{26}
\newcommand{\nCliffOneFive}{145}

\newcommand{\nLengthsDouble}{three}

\newcommand{\nRoundCXFive}{144}
\newcommand{\predDevMaxDouble}{11}
\newcommand{\predDevMaxHalf}{17}
\newcommand{\predDevMeanDouble}{3}
\newcommand{\predDevMeanHalf}{6}
\newcommand{\qFreeEleven}{5.3}
\newcommand{\qFreeErrEleven}{0.4}
\newcommand{\qFreeErrFifteen}{0.7}
\newcommand{\qFreeErrFive}{0.1}
\newcommand{\qFreeErrNine}{0.2}
\newcommand{\qFreeErrSeven}{0.3}
\newcommand{\qFreeErrThirteen}{0.7}
\newcommand{\qFreeFifteen}{6.9}
\newcommand{\qFreeFive}{2.7}
\newcommand{\qFreeNine}{4.8}
\newcommand{\qFreeSeven}{4.3}
\newcommand{\qFreeThirteen}{6.1}
\newcommand{\qSlope}{0.93}
\newcommand{\qSlopeErr}{0.08}
\newcommand{\rLawEleven}{39}

\newcommand{\rLawFifteen}{40}
\newcommand{\rLawFive}{27}

\newcommand{\rLawNine}{34}
\newcommand{\rLawSeven}{34}
\newcommand{\rLawThirteen}{38}
\newcommand{\rRawFive}{2.7}
\newcommand{\rRawNine}{3.2}
\newcommand{\rRawSeven}{3.0}
\newcommand{\rScaledDoubleFive}{26}
\newcommand{\rScaledDoubleNine}{33}
\newcommand{\rScaledDoubleSeven}{34}
\newcommand{\rScaledHalfFive}{27}
\newcommand{\rScaledHalfNine}{35}
\newcommand{\rScaledHalfSeven}{39}

%% file: si_appendix.tex
\clearpage
\newgeometry{layoutsize={8.5in,11in},layouthoffset=0pt,layoutvoffset=0pt,margin=1in,footskip=30pt}
\onecolumn
\setlength{\headwidth}{\textwidth}
\fancyfoot[RE,LO]{}
\fancyfoot[LE,RO]{\footerfont\textbf{\thepage}}
\setcounter{equation}{0}
\setcounter{table}{0}
\setcounter{section}{0}
\renewcommand{\thetable}{S\arabic{table}}
\renewcommand{\theequation}{S\arabic{equation}}
\renewcommand{\theHtable}{S\arabic{table}}
\renewcommand{\theHequation}{S\arabic{equation}}
\renewcommand{\theHsection}{S\arabic{section}}
\AtBeginEnvironment{tabular}{\sffamily\fontsize{9}{11.5}\selectfont}
\fontsize{10}{12.5}\selectfont
\begin{center}
{\Large\bfseries Supporting Information for}\\[1.5ex]
{\large\bfseries A scaling law for logical gate error in color codes}\\[1.5ex]
Ziqing Guo, Ziwen Pan, and Jan Balewski
\end{center}

\noindent\textbf{This appendix includes:} Supporting text (sections 1 to 8); Tables S1 to S3.

\bigskip

Equation numbers without the prefix S refer to the main text.

\section{Derivation of the Law and of Its Predictions}

\paragraph{The law and its minimum.}
One unit consists of $b$ logical Cliffords and one correction round. Under the first assumption of the main text, the unit holds the fault content $x=b\lambda+\nu$, and under the second assumption it fails with probability $C_t x^{t+1}$, where $t=(d-1)/2$. A sequence of $M$ Cliffords contains $M/b$ units, so the error per Clifford is the failure probability of a unit divided by $b$, which is Eq.~1. Its logarithmic derivative is
\begin{equation}
\frac{d\ln\epsilon}{db}=\frac{(t+1)\lambda}{b\lambda+\nu}-\frac{1}{b},
\end{equation}
which is negative for $b<\nu/(t\lambda)$ and positive for $b>\nu/(t\lambda)$. The error therefore has one interior minimum, at $b^*=\nu/(t\lambda)$. At the minimum, the unit holds the fault content $x^*=\nu(1+1/t)$, i.e., the gates of the unit contribute a fraction $1/(t+1)$ of all faults, and
\begin{equation}
\epsilon^*=\frac{C_t\,(x^*)^{t+1}}{b^*}=C_t\,t\,\lambda\,\nu^{t}\left(1+\tfrac{1}{t}\right)^{t+1},
\end{equation}
which is Eq.~2. In units of $b^*$, the curve is
\begin{equation}
\frac{\epsilon(b)}{\epsilon^*}=\frac{b^*}{b}\left[\frac{t+b/b^*}{t+1}\right]^{t+1},
\end{equation}
so its shape depends only on $\nu/\lambda$ and on the exponent, and $b^*$ decreases as $1/t$ at constant $\nu/\lambda$.

\paragraph{Suppression factor.}
Let $C_t=c\,x_{\mathrm{th}}^{-(t+1)}$ with a constant $c$ and a threshold fault content $x_{\mathrm{th}}$. Then
\begin{equation}
\epsilon^*(t)=c\,t\,\frac{\lambda}{\nu}\left(\frac{\nu}{x_{\mathrm{th}}}\right)^{t+1}\left(1+\tfrac{1}{t}\right)^{t+1},
\end{equation}
and the ratio of the minimum errors of two successive distances is
\begin{equation}
\Lambda_{t\to t+1}=\frac{\epsilon^*(t)}{\epsilon^*(t+1)}=g(t)\,\frac{x_{\mathrm{th}}}{\nu},
\qquad
g(t)=\frac{t\,(1+1/t)^{t+1}}{(t+1)\left[1+1/(t+1)\right]^{t+2}},
\end{equation}
which defines the factor $g(t)$ of the main text. The factor $g(t)$ is $\gModelOne$, $\gModelTwo$, and $\gModelThree$ for $t=1$, 2, and 3, and it approaches 1 for large $t$, because $(1+1/t)^{t+1}$ approaches $e$. A memory experiment is the unit without gates. Its failure probability per round is $C_t\nu^{t+1}$, and its suppression factor is $x_{\mathrm{th}}/\nu$ without the factor $g(t)$; the gate suppression factor at the best interval is therefore $g(t)$ times the memory value.

\paragraph{Threshold interval.}
At a common interval $b$, the errors of two successive distances are equal when $C_t x^{t+1}=C_{t+1}x^{t+2}$, i.e., when $x=C_t/C_{t+1}=x_{\mathrm{th}}$. With $x=b\lambda+\nu$, this condition gives the threshold interval
\begin{equation}
b_{\mathrm{th}}=\frac{x_{\mathrm{th}}-\nu}{\lambda}=\frac{\nu}{\lambda}\left(\frac{x_{\mathrm{th}}}{\nu}-1\right),
\label{eq:bth}
\end{equation}
which is the same for every pair of distances. For $b<b_{\mathrm{th}}$, the larger code has the lower error. The second assumption is a leading-order statement for $x\ll x_{\mathrm{th}}$, so Eq.~1 applies below $b_{\mathrm{th}}$.

\paragraph{Gate-noise scale.}
If the error probabilities of the logical gates alone are multiplied by $S$, then $\lambda$ becomes $S\lambda$ and $\nu$ does not change. Eq.~2 then gives $b^*\to b^*/S$ and $\epsilon^*\to S\epsilon^*$. The first assumption alone gives a statement that is independent of the power law: The failure probability of a unit, $b\,\epsilon$, is a function of the fault content $Sb\lambda+\nu$, so it depends on $b$ and $S$ only through the product $Sb$.

\section{Fault Counts of a Round and of a Clifford}
We count the noise channels in the generated circuits and weight each channel by its probability. At $d=5$, one correction round applies $\nRoundCXFive$ CNOT gates to the two blocks, and one average logical Clifford applies $\nCliffCXFive$ CNOT gates and $\nCliffOneFive$ one-qubit gates. The expected number of faulty gates in a round, divided by that in a Clifford, is $\rRawFive$, $\rRawSeven$, and $\rRawNine$ for $d=5$, 7, and 9. The fitted ratio $\nu/\lambda$ of Table~\ref{tab:law} is $\damageFive$, $\damageSeven$, and $\damageNine$ times larger than these values.

\section{Fits of the Law}
Table~\ref{tab:law} lists the fits of Eq.~1 to the intervals $b\leq\bMaxFit$, with $\nu/\lambda$ and the prefactor as the two free parameters at each distance. For $d=5$, 7, and 9, each fit uses 14 intervals. For $d\geq11$, the errors come from two sequence lengths and have larger uncertainties: The maximum deviations are larger, but the reduced $\chi^2$ is not.

\begin{table}[h]
\centering
\caption{The law of Eq.~1 fitted to the intervals $b\leq\bMaxFit$. The measured $b^*$ is the minimum of a quadratic in $\ln b$ with its 95\% interval. The free exponent is from a fit with three parameters; the law predicts $t+1$. The maximum deviation is the largest relative difference between the fit with two parameters and the data.}
\label{tab:law}
\begin{tabular}{@{}lccccccc@{}}
\toprule
$d$ & $\nu/\lambda$ & $b^*$, law & $b^*$, measured & Free exponent & $t+1$ & $\chi^2/\mathrm{dof}$ & Max.\ deviation (\%)\\
\midrule
5 & $\rLawFive$ & $\bStarLawFive$ & $\bStarDecFive$ ($\bStarLoDecFive$--$\bStarHiDecFive$) & $\qFreeFive\pm\qFreeErrFive$ & 3 & $\chiLawFive$ & $\devLawFive$\\
7 & $\rLawSeven$ & $\bStarLawSeven$ & $\bStarDecSeven$ ($\bStarLoDecSeven$--$\bStarHiDecSeven$) & $\qFreeSeven\pm\qFreeErrSeven$ & 4 & $\chiLawSeven$ & $\devLawSeven$\\
9 & $\rLawNine$ & $\bStarLawNine$ & $\bStarDecNine$ ($\bStarLoDecNine$--$\bStarHiDecNine$) & $\qFreeNine\pm\qFreeErrNine$ & 5 & $\chiLawNine$ & $\devLawNine$\\
11 & $\rLawEleven$ & $\bStarLawEleven$ & $\bStarDecEleven$ ($\bStarLoDecEleven$--$\bStarHiDecEleven$) & $\qFreeEleven\pm\qFreeErrEleven$ & 6 & $\chiLawEleven$ & $\devLawEleven$\\
13 & $\rLawThirteen$ & $\bStarLawThirteen$ & $\bStarDecThirteen$ ($\bStarLoDecThirteen$--$\bStarHiDecThirteen$) & $\qFreeThirteen\pm\qFreeErrThirteen$ & 7 & $\chiLawThirteen$ & $\devLawThirteen$\\
15 & $\rLawFifteen$ & $\bStarLawFifteen$ & $\bStarDecFifteen$ ($\bStarLoDecFifteen$--$\bStarHiDecFifteen$) & $\qFreeFifteen\pm\qFreeErrFifteen$ & 8 & $\chiLawFifteen$ & $\devLawFifteen$\\
\bottomrule
\end{tabular}
\end{table}

The free exponent increases by $\qSlope\pm\qSlopeErr$ per distance step, against the predicted value of 1. At the measured minimum of each curve, the error per Clifford is $\epsStarFive$, $\epsStarSeven$, $\epsStarNine$, $\epsStarEleven$, $\epsStarThirteen$, and $\epsStarFifteen$ for $d=5$ to 15, so the suppression factor per distance step is $\LambdaStarFiveSeven$, $\LambdaStarSevenNine$, $\LambdaStarNineEleven$, $\LambdaStarElevenThirteen$, and $\LambdaStarThirteenFifteen$, with a geometric mean of $\LambdaStarMean$.

The cost of a wrong interval is not symmetric. The ratio $\epsilon(60)/\epsilon(12)$ is $\rSTFiveBSixty$, $\rSTSevenBSixty$, and $\rSTNineBSixty$ for $d=5$, 7, and 9, whereas $\epsilon(6)/\epsilon(12)$ stays between $\rSTNineBSix$ and $\rSTSevenBSix$. An interval that is too short therefore costs little, and an interval that is too long costs more with every distance step.

\section{Distance Suppression and Threshold Interval}
At $b=12$, the error per Clifford is $\epsSTFiveBTwelve$, $\epsSTSevenBTwelve$, and $\epsSTNineBTwelve$ for $d=5$, 7, and 9, i.e., $\gainFive$, $\gainSeven$, and $\gainNine$ times below the unencoded error $\epsilon_0$ of section~6. The suppression factors are $\Lambda_{5/7}=\LambdaFiveSeven$ (95\% interval $\LambdaFiveSevenLo$--$\LambdaFiveSevenHi$) and $\Lambda_{7/9}=\LambdaSevenNine$ ($\LambdaSevenNineLo$--$\LambdaSevenNineHi$). The measured $\Lambda$ thus increases by $\LambdaRisePercent\%$ from the first step to the second, against a predicted $\LambdaModelRisePercent\%$ from $g(2)=\gModelTwo$ and $g(3)=\gModelThree$. Division by $g(t)$ gives $x_{\mathrm{th}}/\nu=\LambdaInfFiveSeven$ and $\LambdaInfSevenNine$ from the two steps, so one round adds about $\nuOverThPercent\%$ of the threshold fault content. Estimates from two sequence lengths continue to decrease for $d=11$ to 15 and reach $\epsSTFifteenBTwelve$ at $d=15$ and $b=12$, with wider intervals.

With $\nu/\lambda\approx\rLawSeven$ and $x_{\mathrm{th}}/\nu\approx\LambdaInfSevenNine$, Eq.~\ref{eq:bth} places the threshold interval at $b_{\mathrm{th}}\approx\crossLaw$ without a further fit. The measured curves of $d=7$ and 9 cross at $b\approx\crossSevenNine$, and those of $d=5$ and 7 approach each other and extrapolate to a crossing at $b\approx\crossFiveSeven$. Above $b=\bMaxFit$, the fits of Table~\ref{tab:law} exceed the data by up to $\devLawFullRange\%$ at $b=\bGridMax$, where the errors of $d=5$, 7, and 9 are $\epsTopFive$, $\epsTopSeven$, and $\epsTopNine$, about twice the unencoded error.

\section{Gate-Noise-Scale Test}
Table~\ref{tab:scale} lists the results of the gate-noise-scale test for the three distances. The law predicts that the product $S\cdot\nu/\lambda$ does not depend on $S$, that $b^*$ scales as $1/S$, and that $\epsilon^*$ scales as $S$. With the parameters of the $S=1$ fit and no new parameter, the law predicts the scaled curves to within $\predDevMaxDouble\%$ ($S=2$) and $\predDevMaxHalf\%$ ($S=0.5$) over the intervals with $Sb\leq\bMaxFit$; the mean deviations are $\predDevMeanDouble\%$ and $\predDevMeanHalf\%$. At equal $Sb$, the unit failure probabilities $b\,\epsilon$ differ from those for $S=1$ by $\collapseMeanDouble\%$ and $\collapseMeanHalf\%$ on average, and by at most $\collapseMaxDouble\%$ and $\collapseMaxHalf\%$.

\begin{table}[h]
\centering
\caption{Gate-noise-scale test. The noise of the logical Clifford layers is multiplied by $S$ at fixed round noise. $b^*$ and $\epsilon^*$ are the measured minimum of each curve; the last column is the ratio of $\epsilon^*$ to its value at $S=1$, for which the law predicts $S$.}
\label{tab:scale}
\begin{tabular}{@{}llcccc@{}}
\toprule
$d$ & $S$ & $S\cdot\nu/\lambda$ & $b^*$ & $\epsilon^*$ & $\epsilon^*/\epsilon^*_{S=1}$\\
\midrule
5 & 2 & $\rScaledDoubleFive$ & $\bStarScaledDoubleFive$ & $\epsStarScaledDoubleFive$ & $\epsStarRatioDoubleFive$\\
5 & 1 & $\rLawFive$ & $\bStarFive$ & $\epsStarFive$ & 1\\
5 & 0.5 & $\rScaledHalfFive$ & $\bStarScaledHalfFive$ & $\epsStarScaledHalfFive$ & $\epsStarRatioHalfFive$\\
\midrule
7 & 2 & $\rScaledDoubleSeven$ & $\bStarScaledDoubleSeven$ & $\epsStarScaledDoubleSeven$ & $\epsStarRatioDoubleSeven$\\
7 & 1 & $\rLawSeven$ & $\bStarSeven$ & $\epsStarSeven$ & 1\\
7 & 0.5 & $\rScaledHalfSeven$ & $\bStarScaledHalfSeven$ & $\epsStarScaledHalfSeven$ & $\epsStarRatioHalfSeven$\\
\midrule
9 & 2 & $\rScaledDoubleNine$ & $\bStarScaledDoubleNine$ & $\epsStarScaledDoubleNine$ & $\epsStarRatioDoubleNine$\\
9 & 1 & $\rLawNine$ & $\bStarNine$ & $\epsStarNine$ & 1\\
9 & 0.5 & $\rScaledHalfNine$ & $\bStarScaledHalfNine$ & $\epsStarScaledHalfNine$ & $\epsStarRatioHalfNine$\\
\bottomrule
\end{tabular}
\end{table}

\section{Unencoded Control, Decay Checks, and Fixed Costs}
The unencoded control applies the same RB sequences and the same gate noise to two physical qubits. Its error per Clifford is $\epsilon_0=\epsUnenc$ (95\% interval $\epsUnencLo$ to $\epsUnencHi$), in agreement with the first-order value $\tfrac{3}{4}(\nCXperCl\,p_2+\nOneperCl\cdot\tfrac{4}{5}p_1)=\epsFirstOrder$ for the $\nCXperCl$ CNOT gates and $\nOneperCl$ one-qubit gates of an average Clifford.

A decoder that uses the syndrome history could produce a non-exponential RB decay. At $b=12$, where four sequence lengths are available, the fit of Eq.~3 has a reduced $\chi^2$ of $\chiSTFive$, $\chiSTSeven$, and $\chiSTNine$ for $d=5$, 7, and 9, and the fitted amplitude $A$ lies between $\AminST$ and $\AmaxST$ for $b\leq24$. An interval that exists at only two lengths gives $\epsilon$ without a residual test. A transversal $S$ gate applies the logical $S$ or the logical $S^\dagger$. The choice does not change the RB statistics, because complex conjugation maps a uniform RB sequence to a uniform RB sequence with the same ideal output.

RB also separates the error per Clifford from fixed costs. The fitted offset $\tfrac{3}{4}-A$ comes from operations that do not repeat with $M$, such as the encoder. At $b=12$, the offset falls only from $\offsetSTNine$ at $d=9$ to $\offsetSTFifteen$ at $d=15$, a factor of $\offsetRatioNineFifteen$, whereas $\epsilon$ falls by a factor of $\epsRatioNineFifteen$. A failure probability at one length therefore underestimates the gain from distance.

\section{Decoders with and without Syndrome History}
Table~\ref{tab:decoders} compares the two decoders at the four intervals that exist at all four sequence lengths. Both decoders receive the same circuit samples. With the space-time decoder, the error decreases with distance at every listed interval. With the round-local decoder, it increases with distance for $b\leq24$ and is nearly constant at $b=60$. The failure probability per round of the round-local decoder, $b\,\epsilon$ at $b=6$, is $\roundRLFive$, $\roundRLSeven$, and $\roundRLNine$ for $d=5$, 7, and 9, and it grows with the number of checks. At $b=12$ and $d=15$, the round-local error is $\epsRLFifteenBTwelve$, against $\epsSTFifteenBTwelve$ for the space-time decoder.

\begin{table}[h]
\centering
\caption{Error per logical Clifford for the space-time decoder and the round-local decoder at four correction intervals $b$.}
\label{tab:decoders}
\begin{tabular}{@{}llcccc@{}}
\toprule
Decoder & $d$ & $b=6$ & $b=12$ & $b=24$ & $b=60$\\
\midrule
Space-time & 5 & $\epsSTFiveBSix$ & $\epsSTFiveBTwelve$ & $\epsSTFiveBTwentyFour$ & $\epsSTFiveBSixty$\\
 & 7 & $\epsSTSevenBSix$ & $\epsSTSevenBTwelve$ & $\epsSTSevenBTwentyFour$ & $\epsSTSevenBSixty$\\
 & 9 & $\epsSTNineBSix$ & $\epsSTNineBTwelve$ & $\epsSTNineBTwentyFour$ & $\epsSTNineBSixty$\\
\midrule
Round-local & 5 & $\epsRLFiveBSix$ & $\epsRLFiveBTwelve$ & $\epsRLFiveBTwentyFour$ & $\epsRLFiveBSixty$\\
 & 7 & $\epsRLSevenBSix$ & $\epsRLSevenBTwelve$ & $\epsRLSevenBTwentyFour$ & $\epsRLSevenBSixty$\\
 & 9 & $\epsRLNineBSix$ & $\epsRLNineBTwelve$ & $\epsRLNineBTwentyFour$ & $\epsRLNineBSixty$\\
\bottomrule
\end{tabular}
\end{table}

\section{Comparison with the Helios-1 Hardware Data}
The Helios-1 experiment~\cite{lavasani2026color} reports an error per unencoded two-qubit Clifford of $9.5\times10^{-4}$, which differs from our unencoded control by $\unencDiffPercent\%$, and an error per logical Clifford of $7\times10^{-5}$ at $d=5$ and $b=7$. The latter is $\hwGapFive$ times lower than our error at $d=5$ and $b=12$; our pipeline reaches it only at $d=9$, with $\dataRatioNineFive$ times more data qubits per block.

For the step from $d=3$ to 5, the factor of section~1 is $g(1)=\gModelOne$. The experiment reports $\Lambda=12$ for memory, for which the law predicts $\Lambda\approx\hwLambdaGatePredicted$ for gates at the best interval; it measures $\Lambda\approx9$ for gates.